\documentclass{aa}

\usepackage{graphicx}
\graphicspath{{figures/}}
\usepackage{txfonts}
\usepackage{amssymb} % for \gtrsim, \lesssim
\usepackage{url}
\usepackage[hidelinks]{hyperref} % clickable URLs/DOIs (e.g., the Zenodo data link)
\renewcommand{\linenumbers}{}
\AtBeginDocument{\nolinenumbers}

\begin{document}

\title{Composition and physical properties of 289P/Blanpain\\
from 2024 Phoenicid meteor shower observations}
\titlerunning{Composition and physical properties of 289P/Blanpain}
\authorrunning{S. Abe et al.}

\author{Shinsuke Abe\inst{1,2}
  \and Peter Jenniskens\inst{3}
  \and Daiki Nobe\inst{1}
  \and Takashi Sekiguchi\inst{4}
  \and Hidekazu Hanayama\inst{5}
  \and Shoma Araki\inst{1}
  \and Shunsuke Goto\inst{1}
  \and Eri Tatsumi\inst{6,7}
  \and Seitaro Urakawa\inst{8}
  \and Yuri Shimaki\inst{7}
  \and Tatsuaki Okada\inst{7}
  \and Jun-ichi Watanabe\inst{9,10}}

\institute{Department of Aerospace Engineering, Nihon University, 7-24-1 Narashinodai, Funabashi, Chiba 274-8501, Japan\\
  \email{abe.shinsuke@nihon-u.ac.jp}
  \and Space Science Research Unit (NU-SX), Research Institute of Science and Technology, Nihon University, 1-8-14 Kanda Surugadai, Chiyoda-ku, Tokyo 101-8308, Japan
  \and SETI Institute, 339 Bernardo Ave, Mountain View, CA 94043, USA
  \and The Nippon Meteor Society (NMS), Japan
  \and Department of Physics, School of Medicine, Kurume University, 67 Asahi-machi, Kurume, Fukuoka 830-0011, Japan
  \and Instituto de Astrof\'{i}sica de Canarias, C/ V\'{i}a L\'{a}ctea, s/n E-38205 La Laguna, Tenerife, Spain
  \and Institute of Space and Astronautical Science, JAXA, 3-1-1 Yoshinodai, Chuo-ku, Sagamihara, Kanagawa 252-5210, Japan
  \and National Institute of Technology, Matsue College, 14-4, Nishi-Ikuma, Matsue, Shimane, 690-8518, Japan
  \and National Astronomical Observatory of Japan, 2-21-1 Osawa, Mitaka, Tokyo 181-8588, Japan
  \and Koyama Space Science Institute, Kyoto Sangyo University, Kamigamo Motoyama, Kita-ku, Kyoto, Kyoto 603-8555, Japan}

\date{Received August 12, 2026; accepted December 3, 2026}

\abstract
% context
{The Jupiter-family comet 289P/Blanpain, parent body of the episodic Phoenicid meteor shower, is a candidate target of Japan's next-generation small-body sample return mission. The comet is nearly dormant, so Phoenicid meteors are currently the only direct probe of the material it shed.}
% aims
{We characterize the activity, radiants, and orbits of the 2024 return of the shower and present the first spectra of Phoenicid meteors.}
% methods
{Slitless video spectrographs were operated at two sites in Japan, and 92 Phoenicid orbits triangulated by the SonotaCo, CAMS, and Global Meteor Network were analyzed. Line intensities were measured by fitting the full \ion{Na}{i}, \ion{Mg}{i}, and \ion{Fe}{i} multiplets with a baseline, after aligning the frames on the Na line.}
% results
{The activity peaked at solar longitude $227.395^{\circ}$ (2024 November 9, 15:43 UT; $\sigma \simeq 1.7^{\circ}$) from a radiant at ${\rm RA} \simeq 6.9^{\circ}$, ${\rm DEC} \simeq -5.4^{\circ}$ with $V_{\rm g} \simeq 11.1$ km s$^{-1}$; the mean orbit and rapid radiant drifts indicate relatively recent ejecta of 289P/Blanpain. Two spectra were obtained: a triangulated Phoenicid (Saitama) and a single-station meteor (Ishigaki), whose angular velocity matches the Phoenicids but whose track does not point back to the 2024 radiant; it most likely originates from older, more dispersed ejecta. Both show \ion{Na}{i}, \ion{Mg}{i}, and \ion{Fe}{i} lines only, with early Na release (significant at ${\ge}4\sigma$). The integrated ratios, ${\rm Na:Mg:Fe} = 0.74:0.12:0.14$ and $0.76:0.11:0.13$, agree within their uncertainties and show no Na depletion. The beginning heights place most Phoenicids in groups Ib--IIa, with typical bulk densities of 1.3--1.7 g cm$^{-3}$.}
% conclusions
{Phoenicid meteoroids are fragile aggregates without Na depletion, as expected for their perihelion distance. The results are consistent with 289P/Blanpain preserving primitive material, but meteor spectra at these low speeds cannot by themselves distinguish cometary from asteroidal material.}


\maketitle

\section{Introduction}

Comet 289P/Blanpain is a small, nearly dormant Jupiter-family comet (Tisserand parameter with respect to Jupiter $T_{\rm J} = 2.82$) with an eventful observational history. It was discovered in 1819 (as D/1819~W1) during an unusually close approach to Earth, was subsequently lost for nearly two centuries, and was recovered in 2003 as the apparently asteroidal object 2003~WY$_{25}$, whose orbit matches that of the lost comet \citep{Jewitt2006, Jenniskens2005}. Its effective nucleus diameter of only $\sim$320~m \citep{Jewitt2006} is well below the ${\gtrsim}1$~km typical of Jupiter-family comet nuclei, implying that the present-day object is a surviving fragment of a larger precursor that experienced substantial mass loss or disruption \citep{Jenniskens2008, Fernandez2014}. Despite its dormancy, the object is not entirely inert: weak activity was detected near perihelion in 2003--2004 \citep{Jewitt2006}, and in 2013 it underwent one of the largest cometary outbursts on record ($\Delta m \approx -9$~mag) while near aphelion \citep{Ye2019}. Recent NEOWISE infrared observations near the 2019--2020 perihelion measured dust production rates of only 0.01--0.02 kg s$^{-1}$ and the smallest fractional active area yet reported for any comet; this present-day production is an order of magnitude too small to build the associated meteoroid stream within its $\sim$300~yr dynamical lifetime, pointing instead to a major mass-shedding episode, possibly the rotational disruption of a subkilometer precursor, between the mid-18th century and the 1819 apparition \citep{Kasuga2025}.

Interest in this object has recently intensified because 289P/Blanpain has been identified as a candidate target of Japan's next-generation small-body sample return mission concept for the 2030s \citep{Saiki2025}, which builds on the technological heritage of the Hayabusa2 mission to asteroid Ryugu \citep{Saiki2020}. As a probable D-type body \citep{Jewitt2006, Ye2019}, it may preserve primordial materials that are more primitive than the CI-chondrite-like samples returned from asteroid Ryugu, having potentially escaped the aqueous and thermal alteration experienced by most inner Solar System bodies. Characterizing the physical and chemical nature of its dust in advance of such a mission is therefore of direct programmatic, as well as scientific, value. Moreover, the past mass-shedding events that produced the Phoenicid stream may have left structural traces on the comet itself, such as exposed interior layers, fracture surfaces, or a reaccumulated rubble fabric, so that the mission could also provide direct insight into the processes by which comets fragment. Because the comet itself is nearly inactive, the meteoroids of the Phoenicid meteor shower, which sample the material shed during the comet's active phase, currently provide the only direct observational access to the composition of this body.

The Phoenicid meteor shower, number 254 (PHO) in the shower list of the International Astronomical Union (IAU), is dynamically linked to 289P/Blanpain \citep{Jenniskens2005, Jenniskens2006, Watanabe2005}; such associations of meteoroid streams with mostly dormant comets commonly trace past disintegration events \citep{Jenniskens2008}. The shower is markedly episodic. A spectacular outburst with visual rates of $\sim$100--300 h$^{-1}$ was witnessed on 1956 December 5 from the southern hemisphere \citep{Huruhata1957, Sato2003, Watanabe2005}. Numerical dust-trail models attribute the 1956 outburst to material released around the 1819 apparition, requiring that the comet shed significant mass at that epoch \citep{Watanabe2005, Jenniskens2005}. Subsequent trail modeling predicted renewed encounters with old ejecta in 2008, 2014, and 2019 \citep{Watanabe2008, SatoWatanabe2010}. Weak activity was indeed detected in 2008 \citep{SatoWatanabe2014}, and the 2014 return was confirmed by an international optical and radar campaign, which also constrained the comet's activity in the early 20th century \citep{Fujiwara2017}. Enhanced activity was again recorded in 2019 by video networks \citep{Roggemans2020, Shiba2022, Jenniskensbook2023}. We note that the low-inclination November activity observed since 2019 has also been cataloged under the separate IAU designation 29-Piscids (PIS\#1046), and the appropriate nomenclature is currently under discussion \citep{Jenniskens2020, Roggemans2025}; both designations almost certainly refer to dust from the same disintegrating parent, and we retain the traditional name Phoenicids throughout this paper. Meanwhile, the identity of the parent body itself continues to be examined dynamically: recent stream modeling confirms 289P/Blanpain as the most suitable parent among candidate comets, while not excluding contributions from related bodies \citep{Kovacova2025}.

Meteor spectroscopy probes the elemental composition of meteoroids during ablation in the atmosphere. In the visible range, the spectra of slow (${\lesssim}$20 km s$^{-1}$) meteors of cometary origin are dominated by neutral atomic lines of \ion{Na}{i}, \ion{Mg}{i}, and \ion{Fe}{i}, and the relative intensities of these lines, interpreted with a thermal-equilibrium radiation model, serve as a diagnostic of the volatile-to-refractory element ratio of the meteoroid \citep{Borovicka1993, Borovicka2005, Vojacek2015, Vojacek2019, Matlovic2019, Abe2020}. In addition, the time-resolved behavior of the individual lines diagnoses the physical structure of the meteoroid: preferential early release of Na relative to Mg and Fe indicates porous, fragile aggregates in which volatile Na-bearing phases are exposed to heating before the bulk silicate ablates \citep{Borovicka2005, Capek2009}, as expected for the ``dustball'' structure of cometary meteoroids \citep{Hawkes1975}. Such spectroscopic diagnostics have been applied in detail to major showers such as the Leonids, Perseids, and Geminids \citep{Borovicka1993, Abe2000, Abe2005, Jenniskens2006}, but no meteor spectrum of a Phoenicid has ever been reported, leaving the composition of dust from 289P/Blanpain entirely unconstrained by observation.

Renewed Phoenicid activity around 2024 November 9--14 was forecast from dust-trail calculations by M.~Sato \citep{IMO2023}. We organized a spectroscopic observing campaign in Japan to cover this window. The aims of this paper are twofold. First, we characterize the 2024 return of the shower, its activity profile, radiants, and orbits, using the triangulated meteor orbits of the SonotaCo, Cameras for Allsky Meteor Surveillance (CAMS), and Global Meteor Network video databases, thereby testing the dust-trail predictions and the association with 289P/Blanpain. Second, and centrally, we present the first spectroscopic observations of Phoenicid meteors, which provide the first compositional diagnostics of dust from this comet. Section~2 describes the observations and data reduction, Sect.~3 presents the activity profile, orbits, and spectral results, Sect.~4 discusses the origin of the observed activity and the implications for the structure and composition of Blanpain dust, and Sect.~5 summarizes our conclusions.

\section{Observations and data reduction}

\subsection{Spectroscopic observing campaign}

Spectroscopic observations of the Phoenicid meteor shower were conducted at two sites in Japan: the Ishigakijima Astronomical Observatory of the National Astronomical Observatory of Japan ($24\fdg3735$N, $124\fdg1393$E, altitude 197~m) and a station in Saitama Prefecture ($35\fdg9251$N, $139\fdg4857$E, altitude 30~m). The campaign was timed to cover the activity window predicted for encounters with past ejecta of 289P/Blanpain \citep{Watanabe2005, SatoWatanabe2010, IMO2023}. Sky conditions were clear at both sites. One Phoenicid spectrum was captured at the Saitama site on 2024 November 12 at 11:41:50 UT (20:41:50 Japan Standard Time), and a second at Ishigaki on 2024 November 13 at 13:54:38 UT (22:54:38 Japan Standard Time).

\subsection{Instrumentation}

At the Ishigakijima Astronomical Observatory, we used a SONY $\alpha$7S (ILCE-7S) digital camera recording full-HD video (1920 $\times$ 1080 pixels) at 30 frames s$^{-1}$ in 8-bit RGB color with the S-Log2 tone curve, equipped with a 24~mm f/1.4 lens and a slitless transmission grating (Edmund Optics, 600 grooves mm$^{-1}$) mounted in front of the lens. The field of view was approximately $74^{\circ} \times 46^{\circ}$. This high-sensitivity system covers the wavelength range 400--800~nm; the emission lines in the frame spectra have a width of 6.5~nm full width at half maximum (FWHM), which includes the motion of the meteor during each frame.

At the Saitama site, we used a Watec Neptune 100 analog video camera with a 1/2-inch CCD sensor (720 $\times$ 480 pixels) operating at 30 frames s$^{-1}$, with a 6~mm f/0.8 lens and a slitless 600 grooves mm$^{-1}$ transmission grating. The field of view was approximately $58^{\circ} \times 44^{\circ}$ (determined from the positions of ten stars and Jupiter; the analog video has nonsquare pixels with a vertical-to-horizontal scale ratio of 0.92), the spectral range 400--800~nm, and the emission-line width 11.7~nm FWHM.

Both systems were configured for wide-field, low-light spectroscopic video recording of bright meteors. Video was recorded continuously throughout the observing sessions, and meteor events were identified by frame-by-frame visual inspection.

\subsection{Spectral reduction}

Both spectra were analyzed with a custom analysis pipeline, Hokulele (version 2.4), developed for meteor spectroscopy \citep{Abe2020}. The video frames were converted to linear intensity (inverse S-Log2 for the Ishigaki camera; the Saitama camera was found to be linear within the uncertainty, $\gamma = 0.82 \pm 0.08$, from zeroth-order photometry of stars), and the Saitama frames were resampled to square pixels. Sky background and dark current were removed by subtracting an average of frames following the meteor event; this also suppressed the strong background gradient caused by moonlight in the field of view. The Ishigaki frames were flat-fielded; no flat field was available for the Saitama camera, but the \ion{Mg}{i}, \ion{Fe}{i}, and \ion{Na}{i} lines fall within 35 pixels of each other on the detector, so that the effect on their ratios is small. Lens distortion was corrected with a radial (Brown) model, measured in the laboratory with a calibration chart for the Ishigaki camera and determined from the positions of ten stars and Jupiter for the Saitama camera.

The zeroth-order image of the meteor was tracked and photometered in every frame, and the first-order spectrum was extracted along the dispersion direction relative to it, in a band of $\pm 3$ pixels perpendicular to the dispersion. The pixel-to-wavelength relation follows from the grating equation, $x = f \tan[\arcsin(\lambda/d)]$, with groove spacing $d$ and effective focal length $f$; the dispersion was anchored to the zeroth-order position and the \ion{Na}{i}~D line (589.2~nm), and the \ion{Mg}{i}~b feature reproduces the expected position to within 0.5~pixel (0.6~nm) in the Ishigaki spectrum. For the Saitama camera, $d$ was fixed to the nominal 600 grooves mm$^{-1}$ and the resulting focal length, 649.7~pixels, agrees with the stellar solution ($650.7 \pm 11.7$~pixels). Because the zeroth-order centroid does not exactly coincide with the source of the line emission, the wavelength zero point of each frame was then aligned on the centroid of the \ion{Na}{i} line: frame by frame at Ishigaki, and through a linear trend in time at Saitama, where the Na signal of single frames is weaker. The Na centers of the aligned Ishigaki frames scatter by 0.3~nm ($\chi^2_\nu = 0.26$). Without the alignment, the same fit to the co-added Ishigaki spectrum gives a \ion{Na}{i} intensity that is 11\% lower and ${\rm Na:Mg:Fe} = 0.72:0.15:0.13$ ($\chi^2_\nu = 1.27$ instead of 1.05), a change within the quoted uncertainties.

The instrumental spectral response of the Ishigaki camera was measured in the laboratory with a 3000~K light source as a function of the angle of incidence on the grating, and the color channel (B, G, or R) used at each wavelength follows the crossing points of the channel response curves. The response of the Saitama camera was derived from the first-order spectra of Rigel (B8\,Ia), Jupiter (reflected sunlight, G2\,V), and Aldebaran (K5\,III) recorded with the same camera about seven hours after the meteor (2024 November 12, 18:44 UT), divided by the corresponding spectra of the \citet{Pickles1998} library convolved to the instrumental resolution and corrected for the difference in airmass from the meteor. Rigel, whose spectrum has no strong absorption lines between 500 and 600~nm, was adopted as the reference, and the responses derived from Jupiter and Aldebaran were used to estimate the calibration uncertainty. The noise of each spectrum was measured from two equally wide bands offset by $\pm 20$ (Ishigaki) and $\pm 12$ (Saitama) pixels from the spectrum and was propagated to all intensities.

The line intensities were measured on the co-added spectra by a weighted least-squares fit of the \ion{Na}{i}~1, \ion{Mg}{i}~2, and \ion{Fe}{i}~15 multiplets together with a second-order polynomial baseline (480--620~nm at Ishigaki, 480--630~nm at Saitama). Each multiplet is represented by Gaussian profiles of common width at the wavelengths of all its components (\ion{Na}{i}: 589.00, 589.59~nm; \ion{Mg}{i}: 516.73, 517.27, 518.36~nm; \ion{Fe}{i}~15: 526.95, 532.80, 537.15, 539.71, 540.58, 542.97, 543.45, 544.69, 545.56~nm), with relative strengths fixed to their values in local thermodynamic equilibrium at 4500~K \citep{Borovicka1993}; each of the three intensity fractions changes by less than 0.002 between 4000 and 5000~K. The common width was fitted on the co-added spectra ($\sigma = 2.75 \pm 0.15$~nm at Ishigaki and $4.95$~nm at Saitama) and fixed in the frame-by-frame fits, in which the baseline shape was fixed to that of the co-added spectrum. The \ion{Na}{i}, \ion{Mg}{i}, and \ion{Fe}{i} intensities used in the compositional analysis of Sect.~3.2 are the total intensities of the three multiplets. Systematic uncertainties were estimated by varying the fitting window, the baseline order (1--3), and the line width.

The association of the two meteors with the Phoenicid shower was examined from their time of appearance, the direction and angular velocity of the projected trail, and consistency with the radiant and low entry velocity of the Phoenicid stream predicted for 2024 \citep{IMO2023} and measured by the orbit networks (Sect.~3.1). For the Saitama meteor the association is confirmed independently by two-station triangulation within the SonotaCo network, whereas the single-station Ishigaki meteor agrees with the Phoenicids in angular velocity but not in radiant, and is interpreted as a member of older ejecta of the stream (Sect.~3.2). To trace the temporal evolution of the emission, each event was segmented into its sequential video frames, allowing a frame-by-frame measurement of the brightness of each emission line and an investigation of differential ablation of the meteoroid constituents.

\subsection{Video network data}

The activity, radiants, and orbits of the 2024 Phoenicids were analyzed using triangulated meteor orbits from the Japanese SonotaCo video network \citep{SonotaCo2009}, NASA's CAMS video networks \citep{Jenniskens2011, Jenniskens2016}, and the Global Meteor Network \citep[GMN;][]{Vida2021}, whose data are publicly available.\footnote{\url{https://globalmeteornetwork.org/}} Shower members were isolated by their radiant position and geocentric speed.

\begin{figure}[htbp]
\centering
\includegraphics[width=\hsize]{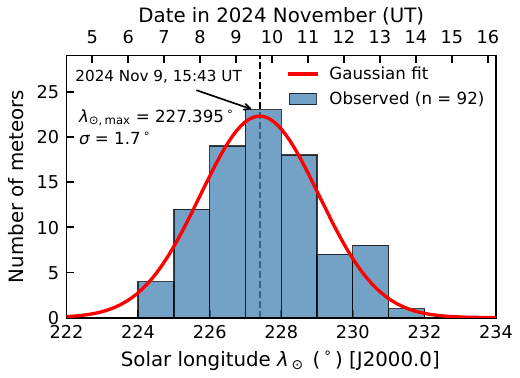}
\caption{Activity profile of the 2024 Phoenicids from the CAMS and GMN triangulated meteors ($n = 92$), in bins of $1^{\circ}$ of solar longitude. The red curve is a Gaussian fit with maximum at $\lambda_{\odot} = 227.395^{\circ}$ (dashed line), corresponding to 2024 November 9, 15:43 UT, and a width of $\sigma = 1.7^{\circ}$. The top axis gives the corresponding date in 2024 November (UT).}
\label{fig:histogram}
\end{figure}

\begin{figure*}[htbp]
\sidecaption
\includegraphics[width=12cm]{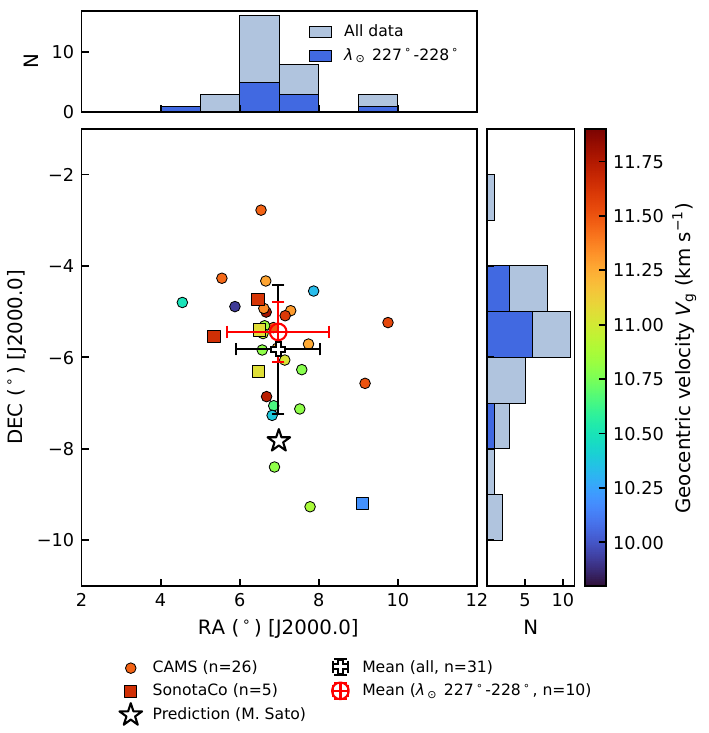}
\caption{Geocentric radiant distribution of the 31 triangulated 2024 Phoenicids listed in Table~\ref{tab:table1}, color-coded by geocentric velocity $V_{\rm g}$ (circles: CAMS; squares: SonotaCo). The open star marks the radiant predicted from the dust trails of 289P/Blanpain \citep{IMO2023}. The black plus and red circle with error bars give the mean radiant and standard deviation of the full sample and of the peak-activity subset ($\lambda_{\odot} = 227^{\circ}$--$228^{\circ}$), respectively; the marginal histograms show the corresponding RA and DEC distributions (light blue: all data; dark blue: peak subset).}
\label{fig:radiant}
\end{figure*}

\section{Results}

\subsection{Activity, radiants, and orbits of the 2024 Phoenicids}

Five Phoenicids were triangulated by the SonotaCo network and 26 by CAMS during the activity interval of solar longitude $\lambda_{\odot} = 225.3^{\circ}$--$232.0^{\circ}$ in 2024 November (Table~\ref{tab:table1}). Within CAMS, two meteors were detected by CAMS California, one by CAMS Florida, ten by CAMS New Zealand, two by the Lowell Observatory CAMS (LO-CAMS) network in Arizona, one by the United Arab Emirates Astronomical Camera Network, one by CAMS Australia, five by CAMS Chile, and four by CAMS Namibia. Ten of these were also detected by GMN cameras deployed within the CAMS New Zealand, CAMS Australia, and LO-CAMS networks, and a further 66 Phoenicids were independently triangulated by the GMN. The temporal distribution of these events (Fig.~\ref{fig:histogram}) shows a distinct activity peak at $\lambda_{\odot} = 227.395^{\circ}$, corresponding to 2024 November 9, 15:43 UT; a Gaussian fit to the combined activity profile gives a width of $\sigma \simeq 1.7^{\circ}$. An independent analysis of the GMN data set identified about 100 Phoenicid orbits in 2024, with a mean orbit in good agreement with the values derived here, and confirmed that the 2024 return was the strongest activity of this stream recorded by the GMN to date \citep{Roggemans2025}.

The SonotaCo meteors span absolute magnitudes from $+1.8$ to $-1.6$ (average $-0.03$), corresponding to relatively large meteoroids of $\sim$1.8~cm diameter ($\sim$4.6~g for an assumed luminous efficiency of 1\%), while the CAMS meteors are mostly fainter, $+3.3$ to $+0.1$ magnitude, corresponding to masses of 0.2--4.2~g and diameters of roughly 0.7--1.7~cm \citep{Jenniskensbook2023}.

The spatial distribution of the radiants of the Table~\ref{tab:table1} meteors is shown in Fig.~\ref{fig:radiant}. The mean geocentric radiant of the 31 triangulated meteors is at right ascension ${\rm RA} = 6.97^{\circ} \pm 1.06^{\circ}$ and declination ${\rm DEC} = -5.82^{\circ} \pm 1.41^{\circ}$ (J2000.0), while the subset around the activity peak ($\lambda_{\odot} = 227^{\circ}$--$228^{\circ}$, $n = 10$) yields ${\rm RA} = 6.97^{\circ} \pm 1.29^{\circ}$, ${\rm DEC} = -5.44^{\circ} \pm 0.66^{\circ}$. The SonotaCo meteors show geocentric velocities $V_{\rm g} = 10.19$--11.64 km s$^{-1}$ and radiants at ${\rm RA} = 5.35^{\circ}$--$9.10^{\circ}$, ${\rm DEC} = -9.20^{\circ}$ to $-4.74^{\circ}$, with a mean solar longitude of $227.48^{\circ}$, in good agreement with the CAMS median ($\lambda_{\odot} = 227.34^{\circ}$). The observed peak occurred somewhat earlier than the predicted trail encounter at $\lambda_{\odot} = 232.08^{\circ}$ \citep{IMO2023}.

\begin{table*}
\caption{Orbital and physical parameters of triangulated Phoenicid meteors observed by the SonotaCo and CAMS meteor networks in 2024, compared to the prediction by M. Sato \citep{IMO2023}.}
\label{tab:table1}
{\footnotesize\setlength{\tabcolsep}{1.7pt}%
    \begin{tabular}{ccccccccccccccccccc}
    \hline
    ID & Date & Time & $\lambda_\odot$ & RA & DEC & $V_{\rm g}$ & Mag & Dur. & Beg. & Term. & $a$ & $q$ & $e$ & $\omega$ & $\Omega$ & $i$ & $P$ & $T_{\rm J}$ \\
      & (2024 Nov) & (UT) & ($^\circ$) & ($^\circ$) & ($^\circ$) & (km s$^{-1}$) &  & (s) & (km) & (km) & (au) & (au) &  & ($^\circ$) & ($^\circ$) & ($^\circ$) & (yr) &  \\
\hline
     Prediction & 14 & 07:37 & 232.08 & 6.99 & $-7.83$ & 10.66 & \ldots & \ldots & \ldots & \ldots & 3.05 & 0.959 & 0.685 & 26.69 & 52.08 & 5.90 & 5.31 & 2.82 \\
\hline \hline
   1 & 7  & 15:33:20 & 225.38 & 5.35 & $-$5.55 & 11.64 & $-$0.61 & 1.15 & 88.76 & 78.87 & 3.25 & 0.930 & 0.710 & 31.95 & 45.980 & 2.21 & 5.86 & 2.71 \\
    2 & 8  & 12:54:36 & 226.27 & 6.46 & $-$4.74 & 11.62 & $+$0.55 & 0.89 & 86.07 & 76.59 & 3.16 & 0.930 & 0.700 & 32.45 & 46.280 & 2.24 & 5.62 & 2.76 \\
    3 & 8  & 13:19:37 & 226.29 & 6.49 & $-$5.40 & 11.06 & $+$1.80 & 0.61 & 88.02 & 80.60 & 2.84 & 0.930 & 0.670 & 32.02 & 46.290 & 2.21 & 4.79 & 2.93 \\
    4 & 11 & 10:54:30 & 229.20 & 6.47 & $-$6.31 & 11.05 & $-$1.55 & 1.20 & 88.33 & 74.37 & 3.08 & 0.940 & 0.700 & 29.28 & 49.210 & 2.42 & 5.41 & 2.79 \\
    5 & 12 & 11:41:51 & 230.24 & 9.10 & $-$9.20 & 10.19 & $-$0.33 & 1.11 & 88.52 & 75.56 & 2.54 & 0.940 & 0.630 & 29.21 & 50.250 & 3.27 & 4.05 & 3.13 \\
\hline
    SonotaCo (n=5) & 9 & 17:40 & 227.48 & 6.77 & $-$6.24 & 11.11 & $-$0.03 & 0.99 & 87.94 & 77.20 & 2.97 & 0.930 & 0.680 & 30.98 & 47.600 & 2.47 & 5.14 & 2.86 \\
\hline \\
  1 & 8  & 01:19:38 & 225.79 & 6.54 & $-$2.78 & 11.45 & $+$1.90 & 0.75 & 89.50 & 79.57 & 2.96 & 0.924 & 0.688 & 33.44 & 45.825 & 1.57 & 5.10 & 2.85 \\
  2 & 8  & 10:18:17 & 226.16 & 9.17 & $-$6.57 & 11.50 & $+$2.50 & 0.32 & 90.00 & 85.56 & 2.90 & 0.923 & 0.682 & 33.72 & 46.243 & 2.95 & 4.94 & 2.88 \\
  3 & 8  & 14:12:11 & 226.33 & 5.55 & $-$4.27 & 11.44 & $+$2.20 & 0.84 & 88.96 & 83.08 & 3.13 & 0.930 & 0.703 & 31.58 & 46.471 & 1.85 & 5.54 & 2.77 \\
  4 & 8  & 22:58:14 & 226.69 & 6.85 & $-$5.35 & 11.47 & $+$2.00 & 0.86 & 88.27 & 78.05 & 3.10 & 0.929 & 0.700 & 31.92 & 46.794 & 2.31 & 5.45 & 2.78 \\
  5 & 9  & 02:25:54 & 226.84 & 7.87 & $-$4.55 & 10.33 & $+$2.00 & 0.69 & 89.37 & 79.62 & 2.42 & 0.930 & 0.616 & 31.71 & 46.944 & 2.04 & 3.77 & 3.22 \\
  6 & 9  & 04:42:18 & 226.93 & 6.66 & $-$4.33 & 11.27 & $-$2.50 & 3.21 & 98.64 & 58.57 & 2.98 & 0.929 & 0.688 & 31.99 & 46.963 & 1.98 & 5.14 & 2.84 \\
  7 & 9  & 04:42:34 & 226.93 & 6.67 & $-$5.01 & 11.78 & $+$2.10 & 1.11 & 92.94 & 79.64 & 3.37 & 0.928 & 0.724 & 31.81 & 46.966 & 2.24 & 6.17 & 2.65 \\
  8 & 9  & 07:59:45 & 227.07 & 6.61 & $-$4.93 & 11.35 & $+$2.60 & 1.86 & 91.57 & 84.07 & 3.06 & 0.930 & 0.697 & 31.53 & 47.192 & 2.14 & 5.36 & 2.80 \\
  9 & 9  & 08:40:05 & 227.10 & 6.57 & $-$5.84 & 10.80 & $+$1.30 & 1.87 & 90.39 & 75.82 & 2.76 & 0.933 & 0.661 & 31.16 & 47.149 & 2.29 & 4.58 & 2.98 \\
  10 & 9  & 10:42:54 & 227.19 & 4.55 & $-$4.80 & 10.49 & $+$2.40 & 0.48 & 88.57 & 82.77 & 2.70 & 0.939 & 0.653 & 29.84 & 47.327 & 1.73 & 4.44 & 3.02 \\
  11 & 9  & 13:14:28 & 227.29 & 7.74 & $-$5.71 & 11.26 & $+$1.80 & 0.76 & 89.68 & 82.32 & 2.95 & 0.929 & 0.685 & 31.92 & 47.399 & 2.48 & 5.06 & 2.86 \\
  12 & 9  & 13:31:54 & 227.30 & 7.29 & $-$4.98 & 11.30 & $+$1.50 & 1.28 & 90.42 & 78.24 & 2.99 & 0.929 & 0.690 & 31.83 & 47.424 & 2.23 & 5.18 & 2.84 \\
  13 & 9  & 13:35:56 & 227.31 & 9.75 & $-$5.24 & 11.54 & $+$2.20 & 0.80 & 89.04 & 81.57 & 2.94 & 0.922 & 0.687 & 33.66 & 47.407 & 2.66 & 5.05 & 2.86 \\
  14 & 9  & 15:16:19 & 227.38 & 7.15 & $-$5.09 & 11.60 & $+$2.30 & 0.98 & 86.72 & 74.19 & 3.23 & 0.929 & 0.712 & 31.68 & 47.479 & 2.29 & 5.80 & 2.72 \\
  15 & 9  & 18:36:24 & 227.52 & 6.86 & $-$7.06 & 10.65 & $+$2.00 & 0.81 & 87.70 & 76.80 & 2.70 & 0.936 & 0.654 & 30.59 & 47.558 & 2.61 & 4.44 & 3.01 \\
  16 & 9  & 21:30:25 & 227.64 & 6.63 & $-$5.31 & 10.84 & $+$1.60 & 1.10 & 90.02 & 74.69 & 2.80 & 0.934 & 0.666 & 30.90 & 47.738 & 2.16 & 4.68 & 2.95 \\
  17 & 10  & 03:16:56 & 227.88 & 6.59 & $-$5.48 & 10.94 & $+$1.40 & 1.01 & 88.84 & 74.97 & 2.88 & 0.934 & 0.676 & 30.63 & 47.982 & 2.21 & 4.89 & 2.90 \\
  18 & 10  & 09:28:43 & 228.14 & 6.95 & $-$5.80 & 11.20 & $+$0.40 & 0.96 & 90.59 & 78.48 & 3.04 & 0.933 & 0.693 & 30.59 & 48.238 & 2.38 & 5.31 & 2.81 \\
  19 & 10  & 13:46:01 & 228.32 & 6.88 & $-$8.40 & 10.80 & $+$1.30 & 0.39 & 88.07 & 84.64 & 2.86 & 0.938 & 0.672 & 29.44 & 48.411 & 2.97 & 4.84 & 2.92 \\
  20 & 10  & 22:51:12 & 228.70 & 7.14 & $-$6.06 & 11.03 & $+$2.00 & 0.58 & 88.07 & 80.93 & 2.97 & 0.935 & 0.685 & 30.16 & 48.795 & 2.44 & 5.12 & 2.85 \\
  21 & 11  & 10:20:49 & 229.18 & 5.88 & $-$4.89 & 9.92 & $+$3.30 & 0.44 & 85.99 & 80.27 & 2.47 & 0.942 & 0.619 & 29.09 & 49.313 & 1.82 & 3.88 & 3.19 \\
  22 & 12  & 01:45:04 & 229.83 & 7.57 & $-$6.27 & 10.78 & $-$4.20 & 1.37 & 90.77 & 70.97 & 2.87 & 0.938 & 0.673 & 29.46 & 49.912 & 2.49 & 4.86 & 2.91 \\
  23 & 12  & 21:55:38 & 230.67 & 6.82 & $-$7.27 & 10.38 & $+$2.60 & 0.68 & 89.03 & 80.04 & 2.76 & 0.944 & 0.658 & 27.86 & 50.763 & 2.57 & 4.58 & 2.98 \\
  24 & 13  & 11:21:08 & 231.23 & 7.78 & $-$9.27 & 10.87 & $+$0.80 & 0.97 & 87.92 & 76.42 & 3.07 & 0.944 & 0.693 & 27.47 & 51.316 & 3.29 & 5.38 & 2.80 \\
  25 & 14  & 00:37:13 & 231.79 & 7.52 & $-$7.13 & 10.80 & $+$2.00 & 0.64 & 89.07 & 80.39 & 3.05 & 0.943 & 0.690 & 27.57 & 51.869 & 2.69 & 5.31 & 2.81 \\
  26 & 14  & 04:58:44 & 231.97 & 6.68 & $-$6.86 & 11.72 & $+$0.10 & 1.51 & 90.02 & 72.15 & 3.99 & 0.942 & 0.764 & 27.11 & 52.003 & 2.69 & 7.97 & 2.43 \\
\hline
    CAMS (n=26) & 9 & 14:30 & 227.34 & 6.86 & $-$5.41 & 11.11 & $+$1.84 & 0.85 & 89.22 & 79.60 & 2.95 & 0.933 & 0.686 & 31.03 & 47.451 & 2.30 & 5.08 & 2.86 \\
    \hline
  \end{tabular}
    } %scale
\tablefoot{
The columns give the date and time of the meteor, $\lambda_{\odot}$ (solar longitude), RA and DEC (right ascension and declination of the geocentric radiant, J2000.0), $V_{\rm g}$ (geocentric velocity), Mag (absolute magnitude), Dur. (duration), Beg. and Term. (beginning and terminal heights), $a$ (semimajor axis), $q$ (perihelion distance), $e$ (eccentricity), $\omega$ (argument of perihelion), $\Omega$ (longitude of ascending node), $i$ (inclination), $P$ (orbital period), and $T_{\rm J}$ (Tisserand parameter with respect to Jupiter). The bottom row of the upper block gives the SonotaCo mean; that of the lower block gives the CAMS median.
}
\end{table*}

The orbital elements derived from the SonotaCo observations are mutually consistent, with semimajor axes $a = 2.54$--3.25~au, perihelion distances $q = 0.93$--0.94~au, and eccentricities $e \simeq 0.63$--0.71. The mean inclination of $i = 2.47^{\circ}$ indicates a nearly ecliptic orbit, and the mean orbital period of $P = 5.14$~yr with $T_{\rm J} = 2.86$ is characteristic of a Jupiter-family comet orbit. The mean orbit closely matches the radiant, speed, and orbit predicted from parent body 289P/Blanpain \citep[prediction by M.~Sato, published in][]{IMO2023}, albeit with slightly smaller eccentricity and inclination.

The daily motion of the radiant implies a well-defined stream structure. The CAMS data give a drift of the Sun-centered radiant per degree of solar longitude of $-1.19^{\circ}$ in longitude and $-0.51^{\circ}$ in latitude, with $+0.08$ km s$^{-1}$ deg$^{-1}$ in geocentric speed. Across the activity profile, the perihelion distance of the meteoroid orbits increases by 0.0032~au deg$^{-1}$, the argument of perihelion changes by $-0.99^{\circ}$ deg$^{-1}$, and the inclination changes by $+0.12^{\circ}$ deg$^{-1}$. Consistent gradients in $q$ and $V_{\rm g}$ are found independently in the GMN data \citep{Roggemans2025}. Such rapid systematic changes of the orbital elements during the Earth's transit of the stream are seen only in relatively recent cometary ejecta \citep{Jenniskens2006}, supporting an origin in the comet's recent (past few centuries) mass-loss history rather than in a dynamically old, dispersed stream.

The SonotaCo meteors began ablating at an average height of 87.94~km and terminated at 77.20~km, with an average duration of 0.99~s; the fainter CAMS meteors began at 89.2~km and ended at 79.6~km (median duration 0.85~s). The average apparent entry velocity is 15.7 km s$^{-1}$. The observed beginning heights are lower than the typical beginning height of ``band I'' (cometary) meteors, empirically described by $H_{\rm b} = 54\,V^{0.195}$ \citep{Vojacek2019}, which gives 92.4~km at $V = 15.7$ km s$^{-1}$. In terms of the beginning-height parameter $k_{\rm c}$, which normalizes the beginning height for the entry speed and is used to classify the thermal resistance of meteoroid materials \citep{Jenniskensbook2023}, the sample has a mean of 97.30~km (median 97.02~km), corresponding to group Ib. Of the 26 CAMS meteors, one falls in group Ia, one in group I, 11 in group Ib, and 13 in group IIa. Most meteors therefore lie low in band I or high in band II. No individual deceleration or ablation fits were performed for these meteors. Instead, we adopt the class-typical bulk densities that \citet[][p.~477]{Jenniskensbook2023} gives for this shower (listed there as PIS), derived from the decelerations and heights of large numbers of CAMS meteors and calibrated on individual meteors observed by the Canadian Automated Meteor Observatory (CAMO): $1.29 \pm 0.41$~g~cm$^{-3}$ for group Ib ($k_{\rm c} = 97$--100~km) and 1.7~g~cm$^{-3}$ for group IIa ($k_{\rm c} = 94$--97~km), where $k_{\rm c} = H_{\rm b} + [2.86 - 2.00 \log v_\infty]/0.0612$ and $v_\infty$ is the apparent entry speed in km~s$^{-1}$. For the Saitama spectral meteor ($H_{\rm b} = 88.52$~km, $v_\infty \approx 15.1$--15.7~km~s$^{-1}$) we obtain $k_{\rm c} = 96.2$--96.7~km, i.e., group IIa. These are typical values for the classes into which the Phoenicids fall, not measurements of individual meteoroids. Detailed ablation modeling of CAMO meteors gives lower bulk densities for Jupiter-family showers, $0.60 \pm 0.16$~g~cm$^{-3}$ on average \citep{Buccongello2024}, partly because of a difference in the density scale; the class-based values should therefore be regarded as upper estimates for fragile cometary material.

\begin{figure}
 \begin{center}
  \includegraphics[width=\hsize]{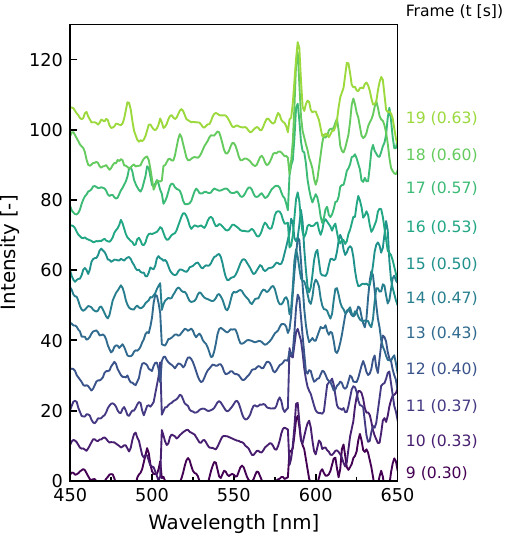}
 \end{center}
 \caption{Time series of spectra of the candidate Phoenicid meteor observed from the Ishigakijima Astronomical Observatory on 2024 November 13, 13:54:38 UT. Emission lines of \ion{Na}{i}, \ion{Mg}{i}, and \ion{Fe}{i} are detected from frame 9 ($t = 0.30$~s) to frame 19 ($t = 0.63$~s), showing clear spectral evolution along the trajectory. The spectra are response-corrected and aligned on \ion{Na}{i}; successive frames are offset by 10 units. Steps near 505 and 582~nm mark the change of color channel. The labels on the right give the frame number and, in parentheses, the time in seconds after the first detection of the meteor.}
 \label{fig:spec_timeseries_ishigaki}
\end{figure}

\begin{figure}
 \begin{center}
  \includegraphics[width=\hsize]{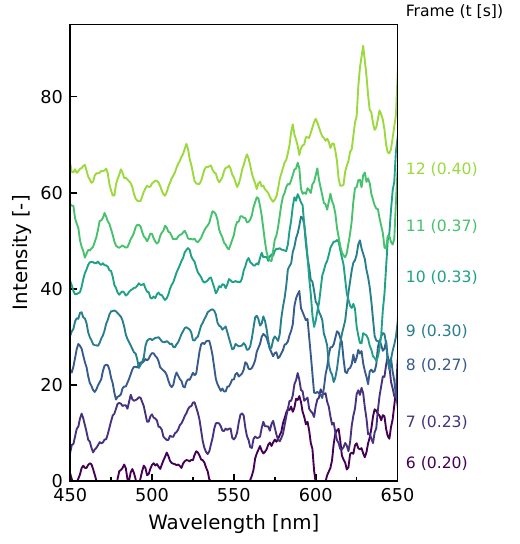}
 \end{center}
 \caption{Time series of spectra of the Phoenicid meteor observed from the Saitama site on 2024 November 12, 11:41:50 UT. Emission lines of \ion{Na}{i}, \ion{Mg}{i}, and \ion{Fe}{i} are detected from frame 6 ($t = 0.20$~s) to frame 12 ($t = 0.40$~s). The spectra are corrected with the response derived from Rigel; successive frames are offset by 10 units. The labels on the right are as in Fig.~\ref{fig:spec_timeseries_ishigaki}.}
 \label{fig:spec_timeseries_saitama}
\end{figure}

\begin{figure}
 \begin{center}
  \includegraphics[width=\hsize]{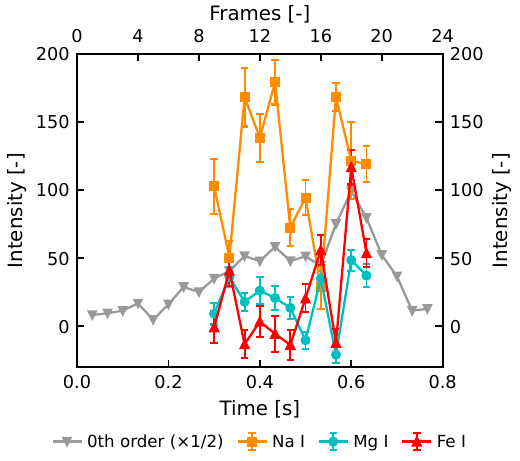}
 \end{center}
 \caption{Temporal evolution of the emission line intensities of the Ishigaki meteor, with $1\sigma$ uncertainties. The gray curve is the zeroth-order (undispersed) light curve, scaled by 1/2. Emission of \ion{Na}{i} rises ahead of \ion{Mg}{i} and \ion{Fe}{i} in the interval $0.3 < t < 0.5$~s (early Na release); the (Mg+Fe)/Na ratio increases from $0.19 \pm 0.05$ (frames 9--14) to $0.61 \pm 0.07$ (frames 15--19). In the early ($t < 0.3$~s) and late ($t > 0.63$~s) phases the zeroth-order image is detected while no first-order emission lines are above the noise.}
 \label{fig:lightcurve_ishigaki}
\end{figure}

\begin{figure}
 \begin{center}
  \includegraphics[width=\hsize]{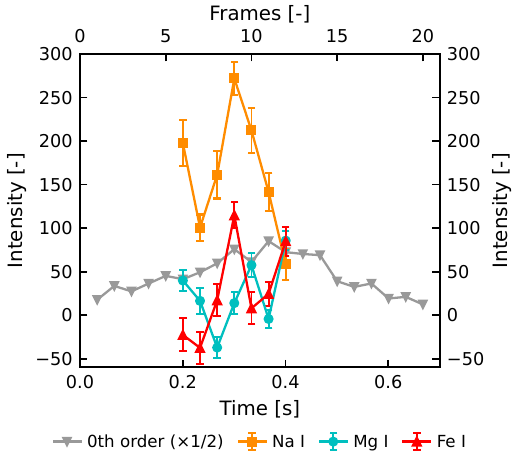}
 \end{center}
 \caption{Temporal evolution of the emission line intensities of the Saitama meteor, with $1\sigma$ uncertainties. The gray curve is the zeroth-order light curve, as in Fig.~\ref{fig:lightcurve_ishigaki}. Emission of \ion{Na}{i} precedes that of \ion{Mg}{i} and \ion{Fe}{i} in the interval $0.2 < t < 0.3$~s; the (Mg+Fe)/Na ratio increases from $0.14 \pm 0.06$ (frames 6--9) to $0.62 \pm 0.10$ (frames 10--12). At the resolution of this camera the \ion{Mg}{i} and \ion{Fe}{i} features overlap, so that their separation in individual frames is uncertain. As at Ishigaki, no first-order emission lines are detected in the early ($t < 0.2$~s) and late ($t > 0.4$~s) phases.}
 \label{fig:lightcurve_saitama}
\end{figure}

\begin{figure}
 \begin{center}
  \includegraphics[width=\hsize]{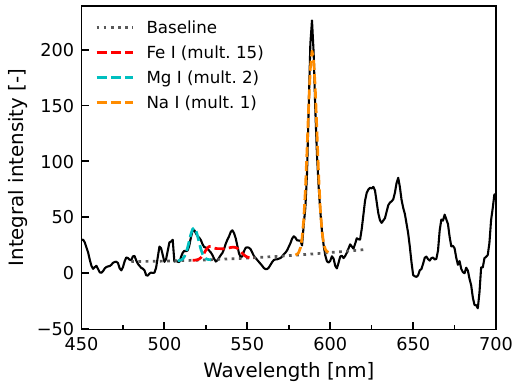}
 \end{center}
 \caption{Combined emission spectrum of the Ishigaki meteor (candidate Phoenicid), integrated over 11 frames (frames 9--19) after alignment on \ion{Na}{i}. The dotted curve is the fitted baseline, and the dashed curves show the fitted \ion{Na}{i}~1, \ion{Mg}{i}~2, and \ion{Fe}{i}~15 multiplets (FWHM = 6.5~nm) added to it.}
 \label{fig:combined_spec_ishigaki}
\end{figure}

\begin{figure}
 \begin{center}
  \includegraphics[width=\hsize]{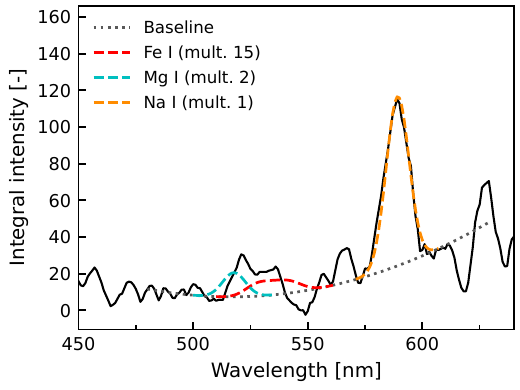}
 \end{center}
 \caption{Combined emission spectrum of the Saitama Phoenicid, integrated over seven frames (frames 6--12). The dotted curve is the fitted baseline, and the dashed curves show the fitted \ion{Na}{i}~1, \ion{Mg}{i}~2, and \ion{Fe}{i}~15 multiplets (FWHM = 11.7~nm) added to it. The response correction becomes unreliable beyond 640~nm.}
 \label{fig:combined_spec_saitama}
\end{figure}

\begin{figure}
 \begin{center}
  \includegraphics[width=\hsize]{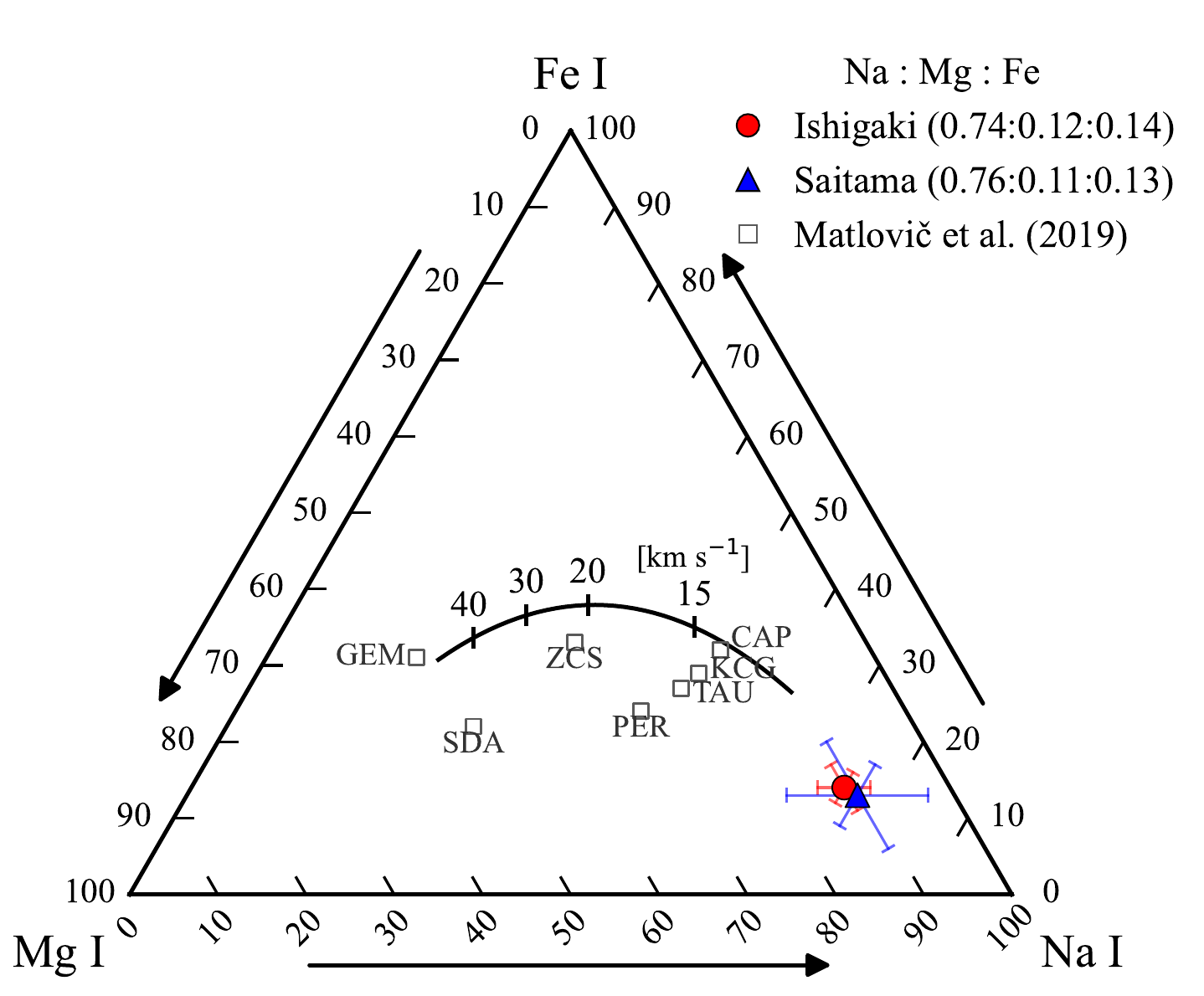}
 \end{center}
 \caption{Ternary diagram of the relative \ion{Na}{i}/\ion{Mg}{i}/\ion{Fe}{i} emission intensities. The solid curve represents the expected chondritic composition as a function of atmospheric entry velocity \citep{Borovicka2005}; the 2024 Phoenicids have an apparent entry velocity of approximately 15.7 km s$^{-1}$ ($V_{\rm g} \simeq 11$ km s$^{-1}$). The Ishigaki meteor (candidate Phoenicid; ${\rm Na:Mg:Fe} = 0.74:0.12:0.14$; red circle) and the Saitama Phoenicid ($0.76:0.11:0.13$; blue triangle) are plotted. The \ion{Fe}{i} intensity is that of the full multiplet~15. The thin bars show the $1\sigma$ uncertainty of each of the three fractions (statistical and systematic combined; Table~\ref{tab:lines}), drawn parallel to the sides of the diagram (Na at constant Fe, Fe at constant Mg, and Mg at constant Na). The open squares are the mean positions of seven meteoroid streams observed with the AMOS spectrographs \citep[][their Fig.~14]{Matlovic2019}: $\alpha$-Capricornids (CAP), Geminids (GEM), $\kappa$-Cygnids (KCG), Perseids (PER), Southern $\delta$-Aquariids (SDA), Taurids (TAU), and $\zeta$-Cassiopeiids (ZCS).}
 \label{fig:ternary}
\end{figure}

\begin{figure}
 \begin{center}
  \includegraphics[width=\hsize]{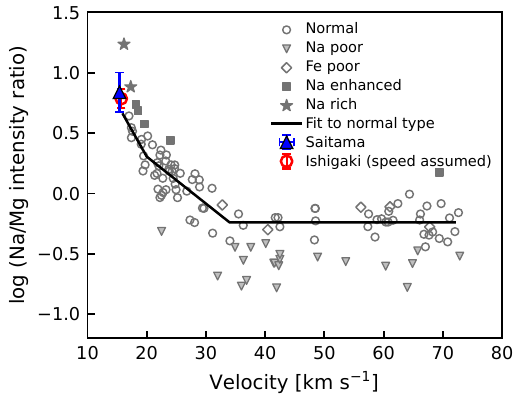}
 \end{center}
 \caption{Intensity ratio Na/Mg as a function of meteor speed. The gray symbols are the faint video meteors of \citet[][their Fig.~2]{Vojacek2019}, by spectral class, and the black line is their fit to the normal-type meteors. The Saitama Phoenicid (blue triangle; $v_\infty = 15.1$--15.7~km~s$^{-1}$) and the Ishigaki meteor (open red circle; plotted at the Phoenicid speed of 15.7~km~s$^{-1}$, which is assumed for this single-station meteor) are shown with their $1\sigma$ uncertainties.}
 \label{fig:namg}
\end{figure}

\begin{table}
\caption{Multiplet fits to the co-added spectra of the Ishigaki meteor (candidate Phoenicid) and the Saitama Phoenicid.}
\label{tab:lines}
\centering
{\small\setlength{\tabcolsep}{3pt}\begin{tabular}{lcc}
\hline
 & Ishigaki & Saitama \\
\hline
Frames co-added & 9--19 & 6--12 \\
Line width (FWHM, nm) & 6.5 & 11.7 \\
S/N \ion{Na}{i} & 23.1 & 19.6 \\
S/N \ion{Mg}{i} & 8.0 & 5.0 \\
S/N \ion{Fe}{i}~15 & 5.9 & 3.7 \\
\hline
Na & $0.74 \pm 0.02 \pm 0.02$ & $0.76 \pm 0.03 \pm 0.07$ \\
Mg & $0.12 \pm 0.01 \pm 0.01$ & $0.11 \pm 0.02 \pm 0.03$ \\
Fe & $0.14 \pm 0.02 \pm 0.02$ & $0.13 \pm 0.03 \pm 0.06$ \\
\hline
\end{tabular}}
\tablefoot{The ratios are normalized to ${\rm Na+Mg+Fe} = 1$. The first uncertainty is statistical, and the second is systematic (fitting window, baseline order, and line width; for Saitama also the choice of the calibration star).}
\end{table}

\subsection{Spectroscopy of two meteors of the 2024 Phoenicid return}

Spectra were successfully obtained for two meteors during the 2024 Phoenicid return, one each from the Ishigakijima Astronomical Observatory and the Saitama site. The two meteors are associated with the Phoenicid shower on different grounds. The Saitama meteor was recorded simultaneously from two stations of the SonotaCo network, so that its atmospheric trajectory and heliocentric orbit are determined by triangulation: it is meteor No.~5 of the SonotaCo block of Table~\ref{tab:table1} (2024 November 12, 11:41:51 UT), and its radiant position, geocentric velocity ($V_{\rm g} = 10.19$ km s$^{-1}$), and orbital elements unambiguously identify it as a Phoenicid. The Ishigaki meteor, in contrast, was recorded from a single station only. To test its association, we calibrated the camera astrometrically with 69 stars in the same recording (accuracy 1--2$'$) and measured the zeroth-order track with three methods that agree to within $0.6^{\circ}$. The angular velocity ($4.4^{\circ}$~s$^{-1}$) agrees with that expected for a Phoenicid, but the backward extension of the track misses the apparent Phoenicid radiant by much more than the radiant dispersion of the triangulated meteors ($1.1^{\circ}$--$1.4^{\circ}$), also when the uncertainties of the track, the stream radiant, and the zenith attraction are included. For a Phoenicid-like entry speed, the closest compatible orbit has a Southworth--Hawkins dissimilarity \citep{Southworth1963} of $D_{\rm SH} \approx 0.15$ with respect to the stream orbit at the same solar longitude; the 31 meteors of Table~\ref{tab:table1} have $D_{\rm SH} \le 0.08$. The Ishigaki meteor therefore does not belong to the compact component that produced the 2024 peak. Its time of appearance, angular velocity, and low-inclination, Jupiter-family-type orbit nevertheless agree with the Phoenicids, and at these low speeds a small orbital difference displaces the radiant by a large angle. We interpret it as most likely originating from older, more dispersed ejecta of 289P/Blanpain, although a single-station observation cannot confirm this and no trail model was computed. Below, the Saitama meteor is the confirmed Phoenicid and the Ishigaki meteor a candidate. Both spectra show prominent atomic emission lines of \ion{Na}{i}, \ion{Mg}{i}, and \ion{Fe}{i}; the co-added spectra detect \ion{Na}{i} at a signal-to-noise ratio (S/N) of about 20, \ion{Mg}{i} at 8 and 5, and the \ion{Fe}{i}~15 multiplet at 6 and 4 (Ishigaki and Saitama, respectively; Table~\ref{tab:lines}); the S/N of the individual frames is given in Table~\ref{tab:snr_frames}. No other atomic species were identified; a broad, unidentified feature near 625--650~nm in both spectra is not discussed further, permitting an analysis of both the elemental composition and the time-dependent ablation behavior.

Figures~\ref{fig:spec_timeseries_ishigaki} and \ref{fig:spec_timeseries_saitama} show the time-resolved spectra. At Ishigaki, line emission became detectable at frame 9 ($t = 0.30$~s after the first detection of the meteor) and persisted until frame 19 ($t = 0.63$~s). At Saitama, line emission was present from frame 6 ($t = 0.20$~s) through frame 12 ($t = 0.40$~s). These intervals correspond to the phase of intensive ablation and excitation of the meteoroid material.

Figures~\ref{fig:lightcurve_ishigaki} and \ref{fig:lightcurve_saitama} present the temporal evolution of the \ion{Na}{i}, \ion{Mg}{i}, and \ion{Fe}{i} intensities together with the zeroth-order (white-light) light curve. Both meteors display a clear early Na release: the \ion{Na}{i} line appears and peaks before the \ion{Mg}{i} and \ion{Fe}{i} lines. In the Ishigaki event, Na emission dominates between $t = 0.3$ and 0.5~s, whereas \ion{Mg}{i} and \ion{Fe}{i} only rise near the end of the trajectory ($t \gtrsim 0.5$~s): the summed (Mg+Fe)/Na intensity ratio is $0.19 \pm 0.05$ in frames 9--14 and $0.61 \pm 0.07$ in frames 15--19. In the Saitama event, \ion{Na}{i} leads the refractory lines between $t = 0.2$ and 0.3~s, with (Mg+Fe)/Na $= 0.14 \pm 0.06$ in frames 6--9 and $0.62 \pm 0.10$ in frames 10--12. In both events the increase is significant at more than $4\sigma$, so that it is not an effect of the lower S/N of the refractory lines in the early frames. In the initial and terminal phases the zeroth-order image of the meteor is detected, but no first-order emission lines are above the noise; the dispersed signal is then below the detection limit.

Figures~\ref{fig:combined_spec_ishigaki} and \ref{fig:combined_spec_saitama} show the frame-integrated spectra (11 frames at Ishigaki and seven frames at Saitama). The multiplet fits reproduce the \ion{Na}{i} resonance doublet at 589.2~nm, the \ion{Mg}{i}~b triplet at 516.7--518.4~nm, and the \ion{Fe}{i}~15 multiplet at 527--546~nm on top of a weak, smooth baseline. In the Ishigaki spectrum a local maximum near 541~nm remains above the fitted profile ($3\sigma$ in the peak bin). The fixed relative strengths cannot follow it, and the data do not show whether it is noise or a contribution of other lines; attributing it entirely to \ion{Fe}{i} would change the ratios to $0.71:0.12:0.17$, within the uncertainties. The different fitted line widths (6.5~nm versus 11.7~nm FWHM) reflect the different dispersions and image scales of the two systems.

Figure~\ref{fig:ternary} compares the relative integrated intensities of \ion{Na}{i}, \ion{Mg}{i}, and \ion{Fe}{i} of both meteors in a ternary diagram, following the classification scheme of \citet{Borovicka2005}. The solid curve marks the locus expected for chondritic composition as a function of entry velocity; at low speeds the expected Na fraction increases strongly because the lower excitation temperatures favor the low-excitation \ion{Na}{i} resonance lines. The Ishigaki meteor yields ${\rm Na:Mg:Fe} = 0.74 \pm 0.03 : 0.12 \pm 0.02 : 0.14 \pm 0.03$ and the Saitama meteor $0.76 \pm 0.08 : 0.11 \pm 0.04 : 0.13 \pm 0.07$ (statistical and systematic uncertainties combined; Table~\ref{tab:lines}); the two agree within the uncertainties. Both lie at a higher Na fraction than the chondritic curve at 15~km~s$^{-1}$. Because the expected Na fraction rises steeply at low speeds and the curve is poorly constrained below $\sim$20~km~s$^{-1}$, we do not interpret this offset as a Na enhancement. For context, Fig.~\ref{fig:ternary} also shows the mean positions of seven streams from \citet{Matlovic2019}, obtained with a different instrument for brighter and faster meteors. All seven have lower Na fractions (0.17--0.51), and the slowest ($\alpha$-Capricornids, $\kappa$-Cygnids, Taurids) lie closest to our meteors.

The Na/Mg intensity ratios, $6.1 \pm 1.1$ (Ishigaki) and $6.9 \pm 2.6$ (Saitama), are about seven times the value of 0.90 given by the normal-type relation of \citet{Matlovic2020} at 15.7~km~s$^{-1}$, which would formally make both meteors Na-rich. However, these class boundaries are not defined below 15~km~s$^{-1}$ and depend on the instrument, and \citet{Matlovic2020} showed that most Na-enhanced and Na-rich spectra of slow meteors reflect the low speed, not the composition (a factor of 40--95 in the Na line of an ordinary chondrite at $\sim$10~km~s$^{-1}$). Figure~\ref{fig:namg} compares the two meteors with the faint video meteors of \citet{Vojacek2019}, whose magnitudes ($-5$ to $+3$) are similar to ours. Their fit to normal-type meteors gives ${\rm Na/Mg} \approx 4.8$ when extrapolated to 15.7~km~s$^{-1}$. Our values lie 0.10 and 0.16~dex above it, comparable to the scatter of their normal-type meteors (0.12~dex below 34~km~s$^{-1}$) and to our uncertainties. Relative to that sample, both meteors follow the normal-type trend. Neither meteor belongs to the Na-poor or Na-free classes \citep{Borovicka2005, Vojacek2019}.

\section{Discussion}

\subsection{Early Na release and the structure of Phoenicid meteoroids}

Both meteors displayed early Na release, significant at more than $4\sigma$ in the (Mg+Fe)/Na ratio (Sect.~3.2), with \ion{Na}{i} emission preceding that of \ion{Mg}{i} and \ion{Fe}{i}. This behavior is commonly observed in fragile cometary meteoroids and is attributed to the relatively high volatility of Na-bearing phases: sodium begins to be released at temperatures well below those required for the bulk evaporation of the Mg- and Fe-bearing silicates, so that in a porous body the Na inventory can be exhausted before the main silicate ablation is complete \citep{Borovicka2005, Abe2008, Capek2009, Vojacek2019}.

The classical ``dustball'' model \citep{Hawkes1975} provides a natural framework: if the meteoroid is a loosely bound, porous aggregate of grains cemented by a lower-boiling-point matrix, heat is conducted into the fine substructure early in the trajectory and volatile constituents are distilled out ahead of the refractory grains. Alternatively, if the meteoroid were compact but chemically heterogeneous, solar heating in interplanetary space could drive slow diffusion of sodium toward the surface, again producing early Na release upon atmospheric entry \citep{Capek2009}. The beginning-height classes of the 2024 Phoenicids are consistent with the porous-aggregate interpretation. Relative to the grain density of primitive carbonaceous chondrites, approximately 2.42 g cm$^{-3}$ \citep{Macke2011}, the class-typical bulk densities of 1.3--1.7 g cm$^{-3}$ (Sect.~3.1) correspond to porosities of roughly 30--50\%, and the lower densities obtained by detailed modeling of Jupiter-family shower meteoroids \citep{Buccongello2024} would imply higher porosities. Because these densities are class-based rather than measured for the two meteors with spectra, the structural interpretation of those two meteors rests mainly on their early Na release.

The low entry velocity is also relevant. At an apparent speed of only $\sim$15.7 km s$^{-1}$, near the low end of possible atmospheric entry speeds, the thermal load rises slowly along the trajectory, widening the temporal separation between the release of volatile Na and the evaporation of the refractory silicates. The behavior observed here is consistent with the differential ablation seen in other slow, volatile-rich streams and contrasts with fast streams such as the Leonids, in which the entire meteoroid is flash-heated and the elements are released nearly simultaneously \citep{Abe2000, Abe2005, Abe2020}.

The strong Na emission of both meteoroids shows that sodium has not been depleted during their residence in interplanetary space. Because prominent Na emission is expected at these low speeds for both cometary and asteroidal material \citep{Matlovic2020}, it does not by itself discriminate between the two. Thermal depletion of Na is efficient only for small perihelion distances; with $q \simeq 0.93$--0.94~au, Phoenicid meteoroids never approach the Sun closely enough for the desorption-diffusion loss mechanisms modeled by \citet{Capek2009} to operate on their $\lesssim$300-yr dynamical age. The observed Na retention is thus fully consistent with the young dynamical age of the stream inferred from both the radiant drift (Sect.~3.1) and the dust-trail chronology, which traces the Phoenicid meteoroids to ejections from the parent in the early 19th century \citep{Jenniskens2005, Watanabe2005, SatoWatanabe2010}.

\subsection{Emission intensity ratios and compositional implications}

The integrated ratios of the two meteors, ${\rm Na:Mg:Fe} = 0.74:0.12:0.14$ (Ishigaki) and $0.76:0.11:0.13$ (Saitama), agree within their uncertainties, although they were recorded with different instruments and calibrated independently. If the Ishigaki meteor originates from older ejecta of the same parent (Sect.~3.2), the two meteoroids sample material released at different epochs and have similar compositions, at the level of the $\sim$0.03--0.08 uncertainties of the Na fraction. The composition of the Phoenicids is constrained firmly only by the Saitama meteor. Both points lie on the Na-rich side of the chondritic curve, consistent with the steep increase of the expected Na fraction at low speed \citep[Sect.~3.2;][]{Borovicka2005, Matlovic2020}.

Grain-scale heterogeneity is a well-established property of cometary dust. In situ measurements of comet 1P/Halley dust by the Giotto and Vega spacecraft revealed particle-to-particle variations of orders of magnitude in the ratios of rock-forming elements \citep{Jessberger1988}; the samples returned from comet 81P/Wild~2 by Stardust contain an unequilibrated assortment of olivine and pyroxene grains spanning nearly the full Mg--Fe solid-solution range \citep{Zolensky2006}; and the COSIMA instrument on Rosetta found similarly variable elemental compositions among dust grains of comet 67P/Churyumov--Gerasimenko \citep{Bardyn2017}. Our two meteors, sampled at the centimeter scale, show no such contrast. Two meteoroids are too few to exclude heterogeneity of the dust of 289P/Blanpain, and a larger spectroscopic sample from future returns is needed to test whether the material shed by this comet around the early 19th century is chemically homogeneous.

\subsection{The 2024 activity and the origin of the Phoenicid stream}

The 2024 return itself informs the origin of the stream. The observed activity peak at $\lambda_{\odot} = 227.395^{\circ}$ ($\sigma \simeq 1.7^{\circ}$) preceded the predicted encounter with the 1743--1819 dust trails at $\lambda_{\odot} = 232.1^{\circ}$ by almost five days \citep{IMO2023}, indicating that the encountered material is more broadly distributed along and across the trails than modeled, as expected if the stream was created by a large-scale fragmentation event rather than by ordinary cometary activity. At the same time, the rapid radiant and orbital-element drifts across the activity period (Sect.~3.1) indicate relatively recent, still poorly dispersed ejecta \citep{Jenniskens2006}. The GMN analysis of the 2019, 2024, and 2025 returns shows a coherent progression of perihelion distance and geocentric velocity across the activity window, connecting our 2024 meteors to the same stream complex \citep{Roggemans2025}. Whether this early-November low-inclination activity is best cataloged under PHO\#254 or as the 29-Piscids (PIS\#1046) remains a nomenclature question \citep{Jenniskens2020, Roggemans2025}; dynamically, all of this material appears to trace back to the disintegration products of D/1819~W1 (Blanpain) \citep{Jenniskens2005, Watanabe2008, SatoWatanabe2010}. Independent stream modeling likewise identifies 289P/Blanpain as the most suitable parent among the candidate comets, while noting that related bodies cannot be fully excluded \citep{Kovacova2025}. Our spectroscopic result, Na-, Mg-, and Fe-bearing material without Na depletion on a $T_{\rm J} \approx 2.9$ orbit, is consistent with this picture, although the spectra alone do not discriminate between cometary and asteroidal material at these low entry speeds (Sect.~4.1).

\subsection{Implications for 289P/Blanpain and its sample return}

The spectroscopic properties of the two meteors, namely the absence of Na depletion, the early Na release, and Na:Mg:Fe ratios that agree between the confirmed Phoenicid and the candidate, together with the beginning heights of the 2024 Phoenicids, which are typical of fragile material, are consistent with primitive, unheated aggregates, but they do not by themselves establish a cometary rather than an asteroidal composition. There is no indication of the Na depletion that characterizes thermally processed (small-perihelion) or aged meteoroid populations \citep{Borovicka2005, Vojacek2019}. The spectra are therefore consistent with, but do not test, the classification of 289P/Blanpain as a primitive, D-type-like body \citep{Jewitt2006, Ye2019}. A more direct probe of hydrogen-bearing constituents, such as hydrated minerals and organics, is the H$\alpha$ line \citep{Matlovic2022, Vojacek2025}; its high excitation makes a detection unlikely at Phoenicid speeds, but it should be targeted by future, more sensitive observations of this candidate sample return target \citep{Saiki2025}.

Furthermore, the mass-budget argument of \citet{Kasuga2025}, that the stream requires a mass supply far exceeding the comet's current production, most likely by fragmentation of a subkilometer precursor around 1743--1819, implies that the Phoenicid meteoroids sample the interior of that precursor body, not merely its irradiated surface. Access to subsurface material unmodified by space weathering is a prime objective of modern small-body exploration; Hayabusa2, for example, employed a dedicated kinetic impact experiment to excavate and collect subsurface material on asteroid Ryugu, whose surface and returned samples have been characterized in detail \citep{Kitazato2019, Sugita2019, Watanabe2019, Saiki2020, Tsuda2020, Tachibana2022, Nakamura2023}. The Phoenicids provide such access to the interior of 289P/Blanpain's precursor by natural means, and a larger spectroscopic sample could test whether that interior material is compositionally heterogeneous.

\subsection{Limitations}

Several limitations must be acknowledged. The spectroscopic data set consists of only two meteors, so the agreement of their compositions does not exclude a dispersion within the stream. While the Saitama meteor is confirmed as a Phoenicid by two-station triangulation, the single-station Ishigaki meteor has a Phoenicid-like angular velocity but a track that does not point back to the 2024 radiant; its attribution to older ejecta of the stream is not supported by a trail model, and a second station would have been needed to determine its orbit. Slitless spectroscopy at 6.5--11.7~nm resolution blends the \ion{Na}{i} doublet and the \ion{Mg}{i} triplet, and \ion{Fe}{i} multiplet features overlap with the \ion{Mg}{i}~b triplet, in particular in the Saitama spectrum; the derived intensity ratios therefore carry systematic uncertainties from deblending, from the instrumental response calibration under moonlit conditions, and from the neglect of self-absorption in the strong resonance lines. The response of the Saitama camera is derived from stellar spectra of modest S/N without a flat field; relative to Rigel, the ratio of the sensitivities at \ion{Mg}{i}~b and \ion{Na}{i}~D is about 20\% lower for Jupiter and about 45\% lower for Aldebaran, which is included in the systematic uncertainty. The \ion{Fe}{i}~15 multiplet is detected at only S/N~$\approx 4$ in the Saitama spectrum. These limitations do not affect the robust qualitative results, the detection of Na, Mg, and Fe, the early Na release, and the absence of Na depletion, but the quantitative ratios should be interpreted with appropriate caution; the uncertainties in Table~\ref{tab:lines} include these effects.

\section{Conclusions}

We have presented the first spectroscopic observations of meteors of the Phoenicid meteor shower (one triangulated Phoenicid and one single-station candidate), obtained with slitless video spectrographs at two sites in Japan during the 2024 return of the shower, together with an analysis of the 2024 activity based on SonotaCo, CAMS, and Global Meteor Network orbit data. Our conclusions are as follows.

First, the 2024 Phoenicids peaked at solar longitude $227.395^{\circ}$ (2024 November 9, 15:43 UT), with a Gaussian activity width of $\sigma \simeq 1.7^{\circ}$, from a geocentric radiant at ${\rm RA} \simeq 6.9^{\circ}$, ${\rm DEC} \simeq -5.4^{\circ}$ with $V_{\rm g} \simeq 11.1$ km s$^{-1}$. The mean orbit ($a \simeq 3.0$~au, $q \simeq 0.93$~au, $i \simeq 2.4^{\circ}$, $T_{\rm J} \simeq 2.9$) and the rapid radiant and orbital-element drifts across the activity period identify the material as relatively recent ejecta of comet 289P/Blanpain. The peak occurred almost five days earlier than the predicted encounter with the 1743--1819 dust trails, suggesting that the stream material is distributed more broadly than modeled, as expected for a stream produced by large-scale fragmentation.

Second, the two meteor spectra show emission lines of \ion{Na}{i}, \ion{Mg}{i}, and \ion{Fe}{i} only, and both meteors exhibit early Na release, significant at more than $4\sigma$. Together with beginning heights that place most Phoenicids in groups Ib--IIa, for which typical bulk densities are 1.3--1.7 g cm$^{-3}$, this is consistent with porous, fragile ``dustball'' aggregates in which volatile Na-bearing phases are released ahead of the refractory silicates.

Third, the integrated intensity ratios, ${\rm Na:Mg:Fe} = 0.74 \pm 0.03 : 0.12 \pm 0.02 : 0.14 \pm 0.03$ for the Ishigaki meteor and $0.76 \pm 0.08 : 0.11 \pm 0.04 : 0.13 \pm 0.07$ for the Saitama meteor, measured from the full \ion{Na}{i}~1, \ion{Mg}{i}~2, and \ion{Fe}{i}~15 multiplets after baseline subtraction, agree within their uncertainties and show no Na depletion. The Saitama meteor is a confirmed Phoenicid of the 2024 activity, while the Ishigaki meteor, whose radiant is offset from that of the 2024 activity, most likely originates from older ejecta of the stream. The dust of 289P/Blanpain therefore shows no depletion of sodium, as expected for its perihelion distance; the two meteoroids show no compositional difference, and a larger sample is needed to test whether the grain-scale diversity measured in situ in the dust of comets 1P/Halley, 81P/Wild~2, and 67P/Churyumov--Gerasimenko is also present in this stream.

These results are consistent with the view that 289P/Blanpain, despite its present dormancy, preserves primitive material from the interior of the precursor body that fragmented around the early 19th century, although meteor spectra at these low speeds cannot by themselves distinguish cometary from asteroidal material. Future returns of the shower, including encounters predicted for the 2030s, should be targeted with multistation, higher-resolution spectroscopy to enlarge the sample, resolve the Na~D and Mg~b features, and constrain the compositional dispersion of the stream.

\section*{Data availability}

The figures, reduced spectra, and line intensities presented in this paper are available at Zenodo (\url{https://doi.org/10.5281/zenodo.24581768}).

\begin{acknowledgements}
We thank the staff of the Ishigakijima Astronomical Observatory, NAOJ, for their support during the observing campaign. Global Meteor Network data are used under the CC BY 4.0 license; we thank the GMN volunteers and station operators. We also thank the SonotaCo Network members and the CAMS station operators for their continued observations. P.J. is supported by NASA grant 80NSSC22K1467. S.A. is supported by the MetaNature Research Institute, General Incorporated Association, Japan. This study was conducted as part of the research project titled “Study of next generation small body sample return mission” funded as one of the research challenges for the strategic development study operated by “the Advisory Committee for Space Science/Engineering” (ISAS/JAXA). 
\end{acknowledgements}

\begin{appendix}
\section{Signal-to-noise ratios of individual frames}
\begin{table}[h]
\caption{Signal-to-noise ratios of the \ion{Na}{i}~1, \ion{Mg}{i}~2, and \ion{Fe}{i}~15 multiplets in individual frames.}
\label{tab:snr_frames}
\centering
{\small
\begin{tabular}{lrcrrr}
\hline
Meteor & Frame & $t$ (s) & Na & Mg & Fe \\
\hline
Ishigaki & 9 & 0.30 & 5.0 & 1.2 & $-$0.1 \\
 & 10 & 0.33 & 4.1 & 5.1 & 3.5 \\
 & 11 & 0.37 & 7.9 & 2.8 & $-$1.3 \\
 & 12 & 0.40 & 7.8 & 2.6 & 0.3 \\
 & 13 & 0.43 & 11.0 & 2.3 & $-$0.4 \\
 & 14 & 0.47 & 5.3 & 1.7 & $-$1.3 \\
 & 15 & 0.50 & 7.3 & $-$1.6 & 2.0 \\
 & 16 & 0.53 & 1.8 & 6.4 & 5.1 \\
 & 17 & 0.57 & 15.9 & $-$3.3 & $-$1.2 \\
 & 18 & 0.60 & 4.3 & 6.4 & 9.2 \\
 & 19 & 0.63 & 9.2 & 4.3 & 5.2 \\
\hline
Saitama & 6 & 0.20 & 7.4 & 3.2 & $-$1.2 \\
 & 7 & 0.23 & 6.7 & 1.1 & $-$2.0 \\
 & 8 & 0.27 & 5.9 & $-$3.0 & 0.9 \\
 & 9 & 0.30 & 14.5 & 1.1 & 7.7 \\
 & 10 & 0.33 & 8.2 & 4.2 & 0.4 \\
 & 11 & 0.37 & 6.6 & $-$0.4 & 1.8 \\
 & 12 & 0.40 & 3.3 & 8.0 & 5.1 \\
\hline
\end{tabular}}
\tablefoot{S/N is the fitted multiplet intensity divided by its $1\sigma$ uncertainty (Sect.~2.3); negative values indicate a fitted intensity below zero. Frames are counted from the first detection of the meteor, as in Figs.~\ref{fig:spec_timeseries_ishigaki}--\ref{fig:lightcurve_saitama}. In single frames the \ion{Mg}{i} and \ion{Fe}{i} features are mostly below S/N~$=3$, and at Saitama they overlap at the instrumental resolution.}
\end{table}
\end{appendix}

\end{document}